\documentclass[11pt,letterpaper]{article}

\usepackage[T1]{fontenc}
\usepackage[utf8]{inputenc}
\usepackage[letterpaper,margin=1in]{geometry}
\usepackage{times}
\usepackage{microtype}
\usepackage{setspace}
\usepackage{titlesec}
\usepackage{titletoc}
\usepackage{enumitem}
\usepackage{parskip}
\usepackage[font=small,labelfont=sc,textfont=it,justification=raggedright,singlelinecheck=false,skip=6pt]{caption}
\usepackage{hyperref}
\usepackage{xurl}
\usepackage{xcolor}
\usepackage{fancyhdr}
\usepackage{footmisc}
\usepackage{pifont}      
\usepackage{booktabs}
\usepackage{tabularx}
\usepackage{array}
\usepackage{graphicx}    

\hypersetup{
  colorlinks=true,
  linkcolor=black,
  urlcolor=blue!50!black,
  citecolor=black,
  pdftitle={For Whom the Skill Tolls: Disability and the Unaided Baseline in Artificial Intelligence Deskilling Research (v0.8)},
  pdfauthor={Travis Gilly},
  pdfsubject={cognitive offloading; assistive technology; neurodivergence; executive function; accommodation; special education; school AI policy; research reporting}
}

\titleformat{\section}
  {\normalfont\normalsize\scshape\centering}
  {\thesection.}{0.5em}{}
\titleformat{\subsection}
  {\normalfont\normalsize\itshape}
  {\thesubsection.}{0.5em}{}
\renewcommand{\thesection}{\Roman{section}}
\renewcommand{\thesubsection}{\Alph{subsection}}

\titlecontents{section}
  [3.4em]
  {\addvspace{6pt}\small\scshape}
  {\contentslabel{3.0em}}
  {\hspace*{-3.4em}}
  {\titlerule*[0.5pc]{.}\contentspage}
\titlecontents{subsection}
  [5.8em]
  {\small}
  {\contentslabel{2.5em}}
  {}
  {\titlerule*[0.5pc]{.}\contentspage}

\renewcommand{\footnoterule}{%
  \kern-3pt
  \hrule width 2in
  \kern 2.6pt
}

\newcommand{\fleuron}{\ding{167}}
\newcommand{\fleuronrev}{\reflectbox{\ding{167}}}
\newcommand{\tailpiece}{\begin{center}\fleuronrev\hspace{1.2em}\fleuron\end{center}}
\newcommand{\bylinestamp}{\fleuron\ \ Working paper, December 2026 (v0.8)}

\title{\vspace{-0.5in}{\large\bfseries For Whom the Skill Tolls:\\ Disability and the Unaided Baseline\\ in Artificial Intelligence Deskilling Research\par}}
\author{\normalsize Travis Gilly\\
\small ORCID: 0009-0007-2954-6313\\
\small\textit{Real Safety AI Foundation}\\
\small\textit{Illinois, United States}\\[0.5em]
\small\bylinestamp}
\date{}

\begin{document}

\maketitle
\thispagestyle{empty}

\begin{center}
\textbf{\textsc{Abstract}}
\end{center}

\begin{quote}
\small
\noindent Experiments on artificial intelligence (AI) and skill loss often give people an AI system, take it away, and test what they can do alone. This paper asks for whom that unaided baseline does not ring true. An audit of 24 such studies, including all 15 in a recent comparison of AI and learning experiments (5,546 participants), finds that 17 recorded the gender of their participants, 18 recorded age, and one recorded disability. That study reported three disabled participants. The paper builds its argument on the audit. One unaided score cannot describe a person with a high ceiling and holes in the floor, the uneven profile common in neurodevelopmental disability, because the test finds the hole that the tool was adopted to cover. The findings have also been applied beyond the people who were studied. Results from studies that never mention disabled people are cited as cautions about students with learning disabilities, and their vocabulary has reached school systems that are restricting AI, much as the 2016 federal opioid guideline was applied to patients it was never written for. Schools have their own precedent: for generations, deaf children were kept from signing so that they would learn to speak. The harm is real, and disabled people have the most to gain from AI and the most to lose. A federal appeals court saw both in one dyslexic student: accommodations helped him learn mathematics, while in reading his software did the work for him, and he graduated unable to read. The paper therefore proposes a line between harm and access that never asks who is disabled. It asks whether anyone needs this person to do the task without the tool and, where the person is trying to learn it, whether the frustration the tool removed was productive or destructive.
\end{quote}

\vspace{1em}

{\small\noindent\textbf{Keywords:} cognitive offloading; assistive technology; neurodivergence; executive function; accommodation; special education; school AI policy; research reporting\par}

\vspace{1em}

\newpage

\section{Introduction}

In the film \textit{WALL-E} (Stanton, 2008), the last human beings live aboard a starship in reclining chairs that hover from place to place. The chairs have become a stock warning about artificial intelligence (AI). One essay on AI at work begins with employees ``slumped in their chairs, their limbs and brains atrophied'' and connects the scene to a survey of 319 knowledge workers about critical thinking (Duperrin, 2025; H.-P.~Lee et al., 2025). An article on the future of cities warns that a life made too simple by AI ``could lead to degeneration: the movie Wall-E depicting such a strange but possible future'' (Kaßens-Noor \& Hintze, 2020). Danaher (2019), who finds a serious argument beneath the satire, describes the passengers as ``obese, slug-like entities, carried about the ship on motorized chairs'' and warns that reliance on machines could turn moral agents into moral patients, who receive what others do for them. To show what a moral patient is like, the article offers children and ``those with severe disabilities'' as examples.

The chairs are wheelchairs. The ship's own advertisement calls them ``all-access hover chairs'' and promises that with them ``even Grandma can join the fun'' (Stanton, 2008). A warning that asks its audience to recoil from people who move through the world by chair has pictured an audience that can stand up. Even a reading of the film that faults its pairing of fatness with laziness as ableist describes the chairs as making their occupants ``fully reliant on machines'' (Žakula \& Matić, 2023, p.~130). The research literature uses the same kind of image. High school students given an AI system used it ``as a `crutch''' (Bastani et al., 2025), and among the staff of a cancer clinic an AI planning tool ``had also become a crutch'' (Ehsan et al., 2026). A crutch is a mobility aid, and the people who use one use it because it works. These figures of speech prove nothing about the findings they accompany. They do suggest whom the writers were picturing.

This paper asks one question of the research on AI and deskilling: for whom does this not ring true? The research has a characteristic experiment. People are given an AI system, the system is taken away, and what they can then do alone is measured. Unaided performance is the baseline, and a decline from it is the harm. For a person whose disability means that some tasks were never going to be done well alone, however hard the person worked at them, that baseline describes the barrier the tool was adopted to remove.

The paper does not dispute the experiments. People who let a system answer for them while they are supposed to be learning do learn less (Bastani et al., 2025; G.~Liu et al., 2026), and disabled people are exposed to that harm along with everyone else. The dispute concerns what the experiments measure, whom they count, and where their conclusions are being applied. The argument has three parts. The first is empirical: an audit of 24 studies finds that most recorded the gender and the age of their participants, and that one recorded disability. The second concerns measurement: one unaided score cannot describe a person who has a high ceiling and holes in the floor. The third concerns use: results from studies that never mention disabled people are already being cited as cautions about students with learning disabilities, and the vocabulary of those results has reached school systems that are restricting AI. The paper then proposes a line between harm and access that never asks who is disabled.

Parts of this argument have been made before. In an article posted in June 2026, the present author argued that the literature on AI dependence proceeds from ``a normative baseline of the non-disabled brain operating at capacity'' and treats offloading as a decline from it (Gilly, 2026a). A second paper observed that the alarm over offloading makes no exception for the disabled people for whom offloading is the accommodation (Gilly, 2026b). Perez Casanovas et al. (2026), examining recent studies, have since argued that experiments on AI and cognition are built around neurotypical thinkers and treat cognitive offloading as a pathology.\footnote{Only the abstract of this article was available at the time of writing, and the description here relies on it.} Seung (2026) weighs the benefits of offloading for students with learning disabilities against the risk of overreliance. Morgan (2026) and Pratt (2026) defend language models as accommodations for neurodivergent writers, Shepherd (2026) argues that bans on generative AI in universities shift harm onto disabled students, and Tang et al. (2026) apply crip theory to the design and evaluation of AI. Research on learning has taken up the same subject: Nakamura (2026) gives a detailed account of when offloading helps a learner and when it harms, and measures both by what the learner can later do alone. Demographic reporting in research on human-centered AI has been audited for gender, age, education, and race (H.~Lee et al., 2026). This paper adds a count of the disabled participants that experiments on AI and skill report, an account of what an unaided score leaves out, and a test for telling harm from access that asks first whether the unaided performance is needed.

Section II describes the audit and the author's position. Section III examines what deskilling experiments measure and whom they count. Section IV turns to the uneven profile. Section V argues that disabled people have the most to gain from AI and the most to lose. Section VI draws the line. Section VII examines how the findings have been used outside the laboratory, and Section VIII answers objections. Section IX proposes changes in reporting, Sections X and XI state the limits of the argument and the work that remains, and Section XII concludes.

\section{Methodology}

\subsection{The Audit}

The paper reports an audit and builds a conceptual argument on it. The audit asks whether studies that measure what people can do after an AI system is removed report disabled participants. It covers two sets of studies. The first was assembled by other researchers for another purpose, so the studies were not chosen to suit this paper's argument. Contractor and Reyes (2026) compared their own experiment with 14 randomized studies of AI and learning. They required, among other criteria, a control group without AI, an outcome measured on an unassisted assessment, at least 50 participants, and a sample of students. Those 14 studies and the experiment by Contractor and Reyes form the first set of 15. The second set has nine further studies that measured what people could do after an AI system was removed and that recruited adults through online platforms, professional programmers, or university students. The second set is illustrative and is not a complete list.

The text of each report, including any appendix bound with it, was searched for a fixed list of terms: disability and its variants; neurodiversity, neurodivergence, neurotypicality, and neurodevelopmental conditions; autism; attention deficit hyperactivity disorder (ADHD); dyslexia, dyscalculia, dysgraphia, and dyspraxia; impairment; learning difficulties and disorders; special education and special needs; individualized education programs (IEPs) and Section 504 plans; accommodation; assistive technology; blindness, deafness, and low vision; mental health and mental illness; neurological and psychiatric conditions; chronic illness and diagnosis; and accessibility. The appendix of Bastani et al. (2025), which is published separately, was searched as well. Each occurrence was coded in context, and a term that referred to something other than the participants was set aside. A study was coded as reporting disabled participants if it stated that any participant had a disability. For comparison, each report was also coded for whether it shows that the researchers recorded the gender or sex of their participants and their age. Statements about exclusion from the sample were noted separately. Table 1 gives the result for each study.

\subsection{Positionality}

The author is autistic and has ADHD, generalized anxiety disorder, and agoraphobia, and uses speech to text software and a large language model every day as assistive technology. The profile described in Section IV, a high ceiling with holes in the floor, is the author's own. That standpoint affected the paper in two ways. It supplied the question the paper asks, which is the first question the author asks of any finding, and it made the chairs in \textit{WALL-E} recognizable as wheelchairs. It gives the author no authority to speak for other disabled people, whose profiles and tools differ, and no finding in the paper depends on the author's experience.

\section{What the Experiments Measure}

\subsection{Give, Take Away, Test}

The best known results share a design. In a field experiment with nearly a thousand high school students, access to a standard chatbot raised grades on practice problems by 48 percent, and when the chatbot was withdrawn those students scored 17 percent lower on an examination than students who had never had it (Bastani et al., 2025).\footnote{A correction to this article appears in the same volume, issue 34, as e2518204122.} In three online experiments, adults who worked with an AI system for 10 to 15 minutes solved fewer problems once it was gone and gave up more often than adults who had never used it (G.~Liu et al., 2026). The test was given immediately, and the authors say that they do not know whether the loss lasts for hours or days. Programmers who used AI on tasks with an unfamiliar library scored 15.4 percentage points lower on a quiz about it than those who had worked without AI (Shen \& Tamkin, 2026). A widely reported study of essay writing followed 54 participants through three sessions and 18 of them into a fourth, in which those who had been writing with a language model wrote without it, and it described the result as an accumulation of ``cognitive debt'' (Kosmyna et al., 2025).

Taken together, the results are mixed. Pooled across the 14 comparison studies, the effect of prior AI access on later unassisted performance is a gain of 0.19 standard deviations, with a 95 percent confidence interval of 0.08 to 0.29 (Contractor \& Reyes, 2026). In the high school experiment the loss largely disappeared when the system gave hints in place of answers (Bastani et al., 2025), and Maier et al. (2026), whose assistant gave a full solution only when it was asked for one, found no significant loss. How a person uses the system appears to matter more than whether the person has one. Researchers in the field have drawn that conclusion themselves (Contractor \& Reyes, 2026; G.~Liu et al., 2026; Shen \& Tamkin, 2026; Siyan et al., 2026), and Section VI builds on it.

\subsection{The Unaided Person as the Norm}

For one purpose the design is the right one. A school that wants to know whether its students learned something has to find out what they can do when the lesson is over. Yan et al. (2025) state the principle clearly: learning ``is characterized by the ability to independently retain and transfer skills,'' and AI ``should be used to support, not replace, independent cognitive effort'' (pp.~435--436). Nakamura (2026) builds the principle into a theory in which offloading either augments learning or erodes it, according to its effect on the learner's ``durable, unaided competence'' (p.~11). The theory grants that ``using tools to think is the human condition'' (p.~7), and the test it gives students is still ``Would I have to do this myself on the transfer task?'' (p.~13). The article does not mention disability, even in its section on equity, which covers prior preparation and access. The problem begins when a test of instruction is treated as a judgment about people.

The most developed version of that judgment is Ferdman's (2025). AI, on this account, threatens to deskill ``our core human capacities,'' which are the capacities ``to know, create, form meaningful relationships, and use our willpower,'' and their inadequate development ``diminishes us as humans'' (p.~3002). The will, meaning the capacity to exert effort and persevere through difficulty, is ``a meta-capacity of sorts,'' because exercising any of the others requires it. Ferdman places responsibility on environments and does not demand heroic effort of individuals, and the account never discusses disability. Its implication for disabled people follows all the same. Regulating attention, planning, prioritizing, and managing time depend on executive functions, and difficulty with them is part of what several disabilities are (Doyle, 2020). If the unaided use of willpower is a measure of humanity, some people were diminished before any machine was switched on.

The same baseline has been written into a mathematical model. Solé et al. (2026), who compare the spread of large language models to that of a virus, define cognitive competence as ``the capacity available to the human when external support is removed.'' In their illustration, which they label an assumption, a person who does not use the systems has a competence of 1, and a person who depends on them has a competence of 0.1. They allow that some uses could raise the figure. What a person can do with the tool is left out of it by definition, and the article does not mention disability.

King (2016) had already shown where such a definition leads, using an imagined person named Dana who has a learning disability. Dana makes decisions as well as anyone when she can draw a diagram of her options, and has great difficulty when she must compare them in her head. A theory that counts only the work done inside the head must conclude that Dana is capable of less, and that the more the diagram helps her, the less she is thinking. King takes that conclusion as a reason to reject the theory.

Disability scholarship has questioned that measure for 40 years. Brisenden (1986) wrote of disabled people, ``We do not use the term `independent' to mean someone who can do everything for themself, but to indicate someone who has taken control of their life and is choosing how that life is led'' (p.~178). Mladenov (2026) applies the same definition to AI and counts an ``overvaluation of self-sufficiency'' among the barriers it can create. Jang et al. (2026), after examining 90 papers on accessibility, propose that the field stop asking ``Can they do it?'' and start asking ``Do they get to decide?'' Bennett et al. (2018) observe that even research on assistive technology takes independence ``for granted as the goal,'' and they open with the disability activist Ki'tay Davidson: ``non-disabled people have had their dependencies normalized'' (p.~161).

One study in the audit shows how complete that normalizing can be. Huang et al. (2025) tested dental students on operative skills after a week of training with or without ChatGPT, and they report that every participant's vision ``was normal or had been corrected to be normal.'' Eyeglasses are assistive technology (World Health Organization, 2024). The study counted the glasses as part of the person, as it should have, and nothing in the report suggests that anyone was asked to take them off for the unassisted test.

\subsection{Who Was Counted}

The 15 studies in the first set analyzed 5,546 participants.\footnote{Sample sizes for the 14 comparison studies are the totals across the arms that Contractor and Reyes (2026) included, as listed in their Table B3; the figure for their own study is the 211 students who attended the first session.} One of the 15 reports disabled participants. Kazemitabaar et al. (2023), in a study of 69 young programmers, state that three each reported one disability (ADHD, a vision impairment, and a hearing impairment), and they checked whether disability was common among the learners who dropped out. The other 14 do not mention disabled participants, disability status, or accommodation. The nine studies in the second set do not mention them either. None of the 24 states that it excluded anyone because of a disability. The vocabulary of disability does appear, however. Two more of the reports use the word impairment, and in both it names what AI did to the participants (Kosmyna et al., 2025; G.~Liu et al., 2026).

\begin{table}[!t]
\centering
\caption{What 24 Studies That Measured Performance After AI Was Removed Recorded About Their Participants}
\label{tab:audit}
\small
\renewcommand{\arraystretch}{1.08}
\begin{tabularx}{\textwidth}{@{}>{\raggedright\arraybackslash}p{1.8in}>{\raggedright\arraybackslash}Xrccc@{}}
\toprule
 & & & \multicolumn{3}{c}{Recorded, according to the report} \\
\cmidrule(l){4-6}
Study & Participants & $N$ & Gender & Age & Disability \\
\midrule
\multicolumn{6}{@{}l}{\textit{First set: Contractor and Reyes (2026) and the 14 studies they compared}} \\
Ba et al. (2024) & Medical interns, China & 77 & Yes & Yes & No \\
Bassner et al. (2026) & Programming students, Germany & 275 & Yes & Yes & No \\
Bastani et al. (2025) & High school students, Turkey & 839 & Yes & No & No \\
Contractor \& Reyes (2026) & Undergraduates, United States & 211 & Yes & Yes & No \\
Dai et al. (2025) & High school students, China & 349 & No & No & No \\
De Simone et al. (2025) & Secondary students, Nigeria & 759 & Yes & Yes & No \\
Fischer et al. (2025) & University students, Germany & 334 & No & No & No \\
Franco et al. (2026) & University students, Britain & 572 & Yes & Yes & No \\
Gan et al. (2024) & Medical students, China & 110 & Yes & Yes & No \\
Hou et al. (2026) & Undergraduates, United States & 95 & No & No & No \\
Huang et al. (2025) & Dental students, China & 187 & Yes & Yes & No \\
Kavadella et al. (2024) & Dental students, Cyprus & 70 & No & Yes & No \\
Kazemitabaar et al. (2023) & Novice programmers, ages 10 to 17 & 69 & Yes & Yes & Yes (3) \\
LearnLM Team (2026) & Secondary students, Sierra Leone & 1,423 & Yes & Yes & No \\
Lehmann et al. (2025) & University students, Germany & 176 & Yes & Yes & No \\
\addlinespace
\multicolumn{6}{@{}l}{\textit{Second set: further experiments}} \\
Chen (2026) & Undergraduates, China & 168 & Yes & No & No \\
Kosmyna et al. (2025) & Students and staff, Boston area & 54 & Yes & Yes & No \\
C.~Liu et al. (2026) & Adults, online platform & 659 & Yes & Yes & No \\
G.~Liu et al. (2026) & Adults, online platform & 1,222 & No & No & No \\
Maier et al. (2026) & Adults, online platform & 704 & Yes & Yes & No \\
Shen \& Tamkin (2026) & Programmers & 52 & No & Yes & No \\
Siyan et al. (2026) & Adults, online platform & 350 & No & Yes & No \\
Welsch (2026) & Adults, online platform & 200 & Yes & Yes & No \\
Wu et al. (2026) & Adults, online platform & 124 & Yes & Yes & No \\
\bottomrule
\end{tabularx}

\vspace{4pt}
\begin{minipage}{\textwidth}
\footnotesize\textit{Note.} Yes means that the report shows the characteristic was recorded, even where it gives no values. Gender includes sex. $N$ in the first set is the total across the arms Contractor and Reyes (2026) compared. $N$ in the second set is the analyzed sample, except for G.~Liu et al. (2026), where it is the number recruited across three experiments. The entry for Siyan et al. (2026) combines two studies, and the entry for Welsch (2026) is the first of two, the only one that removed the system.
\end{minipage}
\end{table}

The silence is selective. Of the 24 reports, 17 show that the researchers recorded the gender or sex of their participants, and 18 show that they recorded age. One shows that they recorded disability. Kosmyna et al. (2025) report the gender, age, university, and level of study of their participants, and they include participants who are nonbinary or who declined to state a gender. Franco et al. (2026) show why such records matter. Across 572 students they found no overall effect of AI access on learning, and they describe that average as masking ``substantial heterogeneity'': women with high grades appeared to benefit most, while the effects for men and for students with low grades were weaker and in some cases negative. The subgroups were small, and the authors urge caution. Even so, an average near zero concealed different results for students of different genders and grades. No study in either set divides its results by disability, and only one reports having collected what it would need to do so.

A review of the field does not supply what the experiments leave out. G.~Wang et al. (2026) examined 123 studies on generative AI, cognitive offloading, and learner agency in higher education. They recorded the country, the discipline, and the participant group of each study, and their review does not mention disability. Thomas et al. (2024), writing for a conference on AI in education, call students with disabilities ``a neglected group'' in that field.

The omission is not unique to experiments on AI. Cunningham et al. (2025) examined 407 reports of randomized trials in the library of Britain's National Institute for Health and Care Research and found that disability was not recorded as a demographic characteristic in any of them; the authors conclude that disability ``is ignored, in trials.'' Among 299 randomized trials of mental health apps, 98 percent reported gender or sex, 97 percent reported age, and 2 percent reported disability (Kirvin-Quamme et al., 2024). In computing education, a review of 510 papers found that 46 percent reported gender and 3 percent reported anything about ability (Oleson et al., 2022).

The closest audit of research on AI leaves out disability as well. H.~Lee et al. (2026) coded what 450 user studies of AI, all published at one leading conference, had reported about their participants. Their concern was fairness, and they warn against applying results to communities that the research did not adequately represent. They tracked gender, age, education, and race or origin, and they recommend that studies report those four along with whatever else is relevant to the study. The word disability does not appear in the article.

With an estimated 16 percent of the world's population disabled (World Health Organization, 2026), disabled people were almost certainly among the thousands of participants in Table 1. The reports do not say so, and a report that does not say whom it covers will be read as covering everyone.

\subsection{Who Was Screened Out}

G.~Liu et al. (2026) provide the clearest case, because they are candid about it. Their first experiment recruited 354 people to solve fraction problems and removed those who solved fewer than 3 of the 12 problems in the learning stage. The authors then recognized a difficulty. Some people in the AI group who could not solve fractions may have submitted correct answers with the system's help and stayed in the sample, while people in the control group who could not solve them were removed. They call this a ``potential confound,'' and their second experiment corrected it with a test taken before anyone had the system. Participants who could not solve at least 1 of 3 basic problems unaided were removed from both groups.

For the question the authors asked, the correction was sound. For the question asked here, it is the most informative passage in the literature. The people an AI system had helped to do something they could not otherwise do appeared in the data as a source of error, and the improved design removed them. The conclusion about what AI does to independent performance is a conclusion about people who could already perform. The article says who was removed. Its abstract does not, and neither does the warning when others repeat it. The authors add that ``students with fewer academic resources may be most vulnerable,'' and people who struggle with a skill are the ones a screen for that skill removes.

Attention checks are a second screen. At least five of the 24 studies removed participants who failed one (Bassner et al., 2026; C.~Liu et al., 2026; G.~Liu et al., 2026; Welsch, 2026; Wu et al., 2026). The last of these recruited 150 people and removed 14 of them for inattentiveness, defined as being ``off-screen'' for at least five seconds on more than three problems. The practice is ordinary, and it has good reasons. It can also remove some kinds of people more often than others. Siritzky et al. (2023) compared the 33 people removed from their own research for failing attention checks with the 919 who were kept, and the people removed had higher scores for symptoms of ADHD and of autism. Whether that happened in the five studies cannot be known from their reports. Two of them say enough to show why it matters. Bassner et al. (2026) removed 177 of 452 students, 26 of them for failing an attention check, and they acknowledge that those who remained ``may differ meaningfully from those who withdrew or were excluded.'' C.~Liu et al. (2026) report that the people they excluded had slightly lower baseline ability than the people they kept, although their main result held when those who had failed an attention check were put back in. An experiment on what AI does to effort and attention has a particular reason to say who was removed for having too little of either.

\section{A High Ceiling and Holes in the Floor}

\subsection{The Uneven Profile}

Doyle (2020) distinguishes two kinds of cognitive profile. In one, a person's abilities sit close together, whether the level is high, average, or low. The other is ``spiky'': the distance between that person's own strengths and weaknesses is large. Doyle associates it with autism, ADHD, dyslexia, and developmental coordination disorder, and reports that difficulty with executive functions is common to these conditions, as are strengths, many of them in higher order thinking. In plainer terms, the ceiling is high and there are holes in the floor. A person may be able to hold an entire argument in mind and be unable to begin the email that would deliver it. The holes are specific, and the height of the ceiling does not show where they are.

Accounts of AI and skill can overlook such a person. Matta (2026), who argues that AI redistributes mental effort and does not simply reduce it, still holds that an infrastructure of ``sustained attention, working memory, tolerance for effortful engagement'' is what ``sets the ceiling on everything above it'' (p.~17). For the person described here, weak attention is a hole in the floor, and the ceiling is as high as it ever was.

A tool can cover a hole without touching the ceiling. For a person with this profile, an AI system that drafts from dictation, keeps a schedule, breaks a task into steps, or remembers where the work stopped supplies what was missing from abilities the person already had. One disabled scholar in a study written by its own participants describes the effect plainly: the system ``keeps me on track'' and preserves momentum (Glazko et al., 2025). A second reports that mental energy is ``randomly there, or not there,'' and that with the system ``I can still get things done when it's not there'' (Glazko et al., 2025).

\subsection{What One Score Leaves Out}

An experiment that randomizes people and compares averages can say with confidence that an AI system lowered average unaided performance. Randomization spreads uneven profiles evenly between the arms, so the comparison itself is sound. Three things are still lost when the result becomes one number.

The first is the person. Consider two people who each take two tests, one of reasoning and one of organizing the work on a page. One scores 60 on both. The other scores 95 and 25. Each averages 60, and the average hides the fact about the second person that would most help anyone teach, employ, or accommodate that person. The second is the distribution of the effect. An average decline may come from people whose skill fell while others, for whom practice was not working, stayed where they were; Franco et al. (2026) found an average near zero that appeared to hide gains for some students and losses for others, and an average alone does not show that this has happened. The third is the outcome itself. Unaided performance matters in proportion to how often a person will be without aid and to what is at stake when that happens. For someone who will use the tool on every working day, a score obtained without it is a measurement of the hole. The hole was there first, and it is the reason for the tool. The evidence is one-sided even for people with no such profile. As Matta (2026, pp.~6--7) observes, a literature that ``measures losses in known functions and gains in no functions will converge on deskilling whether or not deskilling is dominant.''

Effort raises the same question as skill. G.~Liu et al. (2026) also count how often participants skip a problem, and they call the rate ``a clear measure of motivation and persistence, independent of ability,'' because no one was penalized for a wrong answer. For a person who could solve the problem and declines to try, that is a fair reading. For a person who has little energy to spend, or who can tell that the problem will not yield to more effort, skipping is an accurate judgment about where effort should go. Three of the scholars in Glazko et al. (2025) describe using AI to conserve mental energy, so that it can go to the work that matters to them. A skip rate records both decisions as a failure to persist.

\subsection{Floors That Practice Does Not Raise}

The deskilling argument assumes that practice would have worked. G.~Liu et al. (2026) say so in explaining why they chose fractions: ``performance on fraction problems improves with practice.'' For most people and most school subjects the assumption is reasonable, and it is the reason the harm is real. It is an empirical assumption all the same, and it does not hold for every function in every person.

Attention is a good place to test the assumption, because the effort to train it directly has been studied. Westwood et al. (2023) pooled 36 randomized trials of computerized cognitive training for people with ADHD. Training improved working memory and had a small, short term effect on symptoms of inattention. It did not improve tested attention or inhibition, and it did not improve reading or arithmetic. The authors describe working memory training, the kind most widely sold, as producing ``practice-like gains with little transfer away from the trained cognitive domain.'' A small number of trials with longer follow up found later gains in inhibition, reading comprehension, and ratings of executive function, which the authors treat as tentative. That evidence is narrow. It concerns one kind of training, mostly in children, and it does not show that executive function can never improve. It does show that practice at a weak function cannot be presumed to repair it, which is exactly what the unaided baseline presumes.

A survey of 774 adults, 303 of whom reported a diagnosis of ADHD, supports the same conclusion. By their own reports, the two groups were about equally able to devise strategies for staying organized, and those with ADHD had more difficulty keeping to them. The authors recommend help ``at the moment of the performance itself'' (Durand et al., 2020), which is where a tool that keeps the schedule provides it.

Research on learning reached a similar conclusion from different evidence. Some difficulties during study improve later retention, and Bjork and Bjork (2011) named them desirable difficulties. They were careful about the adjective. ``Many difficulties are undesirable during instruction and forever after,'' they write, and a desirable difficulty becomes an undesirable one when the learner lacks ``the background knowledge or skills to respond to them successfully'' (p.~58). Struggle teaches when the person can do something with it. Where it cannot help the person, there was no learning for the tool to take away.

\section{The Most to Gain and the Most to Lose}

Disabled people have the most to gain from AI, and they have the most to lose to it. A widely cited review of cognitive offloading began its advice with the first half of that sentence. Risko and Gilbert (2016) drew two practical implications, and the first was that ``individuals with impaired unaided cognitive ability may particularly benefit from cognitive offloading.'' Their question for future research was how ``those who would benefit the most'' could be ``encouraged to do so.'' A decade later the same term is used as a warning, and the people the review put first are nearly absent from the 24 reports in Table 1.

There is evidence for the gain, although it is limited. Zhang et al. (2026) pooled 29 experiments and quasi-experiments on AI for students with disabilities and found a moderate benefit ($g = 0.59$), which fell to 0.27 after a correction for publication bias. The interventions were robots, tutoring and speech recognition software, and virtual reality, and the search ended in January 2023, two months after ChatGPT was released. Paglialunga and Melogno (2025) reviewed 11 studies of AI interventions for students with learning disabilities, with 3,033 participants, and every study reported a benefit. In one of them, practice with an adaptive arithmetic system produced a large gain for children generally ($d = 0.80$) and one twice as large for children with difficulty in mathematics ($d = 1.63$). The reviewers rated none of the 11 studies at low risk of bias, and they warn that unanimity of this kind is improbable and suggests that negative results went unpublished. The gain is better described as promising than as proven.

Experiments with generative AI have begun to include disabled students. L.-C.~Wang and Kuo (2026) randomly assigned 83 primary school students with dyslexia in Taiwan to 12 sessions of arithmetic word problems, either with a chatbot that prompted them step by step or with ordinary teaching. Afterward, on a test that gave no help with the scored problems, the chatbot group had improved and the other group had not. The study was short, it did not test the students again later, and it admitted only children without ADHD.

The loss is easier to show, because it happens the same way for everyone. A disabled student who is trying to learn and is given the answers loses what any student loses. The danger is greater where the tool arrives in place of teaching. Congress has found that the implementation of the federal special education law ``has been impeded by low expectations'' (Individuals with Disabilities Education Act, 20~U.S.C. \S~1400(c)(4)), and a school that expects little of a child may be content with a device that produces the assignment.

One federal case shows the gain and the loss in the same student. William~A., who is dyslexic, finished high school in Tennessee with a 3.4 grade point average and could not read (\textit{William~A. v. Clarksville-Montgomery County School System}, 2025, p.~657). To write a paper, he dictated the topic, pasted the words into ``an AI software like ChatGPT,'' and pasted the paper it generated back into his own document. The court of appeals wrote that his accommodations had ``masked his inability to read.'' In mathematics, it observed, they had ``helped him learn the regular curriculum,'' and in reading his workarounds ``simply did the work for him'' (p.~660). It affirmed an order for 888 hours of tutoring to teach him to read. The court did not ask whether a disabled student should have such accommodations. It asked what they had done for this one, subject by subject.

Disabled people name the danger themselves. In the study by Glazko et al. (2025), three of the authors named dependence as a risk, and one, who relies on these systems, wrote of the ability to find and weigh information: ``This is a skill I still want to hold onto.''

The loss can appear and disappear within a single experiment, as it does in the second study by G.~Liu et al. (2026). Of the participants given the AI system, 61 percent said they had used it mainly to get answers. On the unassisted test that followed, that group solved 65 percent of the problems, against 77 percent in the control group. Another 27 percent said they had used it for hints or clarification, and they solved 76 percent. The system was the same, and so were the problems. The participants chose how to use it, so the comparison cannot establish cause, but it agrees with the randomized result in Bastani et al. (2025), where a version of the chatbot designed to protect learning largely removed the harm. What separated the groups was which part of the work the system had taken over.

Critics of AI often state the stakes in terms of humanity and dignity, as something users are giving away (Ehsan et al., 2026; Ferdman, 2025). For a person with an uneven profile, the opposite can be true. A person who has been judged for years by the holes in the floor, and who can now show abilities that were always there, has recovered some dignity, or has been granted it for the first time. Glazko et al. (2025) put the point in the language of their field: these systems can help neurodivergent people ``reclaim their agency in systems that diminish their autonomy and self-determination.'' An account of human flourishing that counts only the loss leaves out the people who gained.

\section{Where the Line Falls}

If the same system can harm one person and give access to another, and can do both to one person in a single week, then a line is needed. The obvious candidate is disability itself: offloading is access for disabled people and a hazard for everyone else. That line fails in two ways. It permits the harm to disabled students who are trying to learn, and it makes access depend on proof of a diagnosis. The case of William~A. shows that it fails even for a single person. The student was the same in both subjects, and his accommodations were access in mathematics and harm in reading. The two questions below never ask who is disabled.

\subsection{Does Anyone Need This Person to Do It Without the Tool?}

Sometimes the answer is plainly yes. In the cancer clinic studied by Ehsan et al. (2026), staff who relied on an AI system for radiation treatment plans found that their own planning had slowed, and one said that some of what had been known by heart had been unlearned. Patients need someone in that clinic who can recognize a bad plan. The same is true of a programmer who must supervise code that an AI system wrote (Shen \& Tamkin, 2026), and of a student in a course whose purpose is the skill in question. Matta (2026, p.~8) states the general rule behind the first two cases: delegation is hazardous when the capacity handed over is one the person needs in order to supervise what was delegated.

The person may also be the one who needs it. The scholar who wanted to hold onto a skill gave a complete answer to this question, and no one else is better placed to give it. Where neither the person nor anyone else needs the task done unaided, the loss of the ability to do it unaided harms no one. Few people can still recite the telephone numbers of their friends. An adult with ADHD whose assistant keeps every appointment has lost the ability to miss them.

This question comes before the one Nakamura (2026) gives to students. A student who asks what will have to be done alone on the test has accepted that the test must be taken alone. The question here is whether the test, or anyone who relies on its result, needs the performance to be unaided at all.

\subsection{Which Frustration Did the Tool Remove?}

The second question applies when the person is trying to learn. Frustration in learning comes in two kinds. Productive frustration is the difficulty of the thing being learned, met by a person who can still do something about it. Destructive frustration wears the person out before the learning starts, or continues past the point where effort changes anything. The first is what Bjork and Bjork (2011) call desirable. The second is what a student with dysgraphia meets in the handwriting of a history essay, and what a student with ADHD meets in the ninth step of the instructions for an assignment whose content would have been easy. Murdoch et al. (2020), writing about inclusive education, separate productive from destructive struggle in the same way: the first opens learning up, and the second overwhelms the learner and can shut learning down. Bassner et al. (2026, p.~2), one of the audited studies, ask whether an AI tutor can reduce ``unproductive frustration,'' such as that caused by opaque error messages, and keep ``the productive challenge.'' The question asked here is which of the two a tool has taken away.

Removing productive frustration from someone who is trying to learn is the harm the experiments found. Removing destructive frustration is access, and it leaves the student free to meet the productive kind, sometimes for the first time. Risko and Gilbert (2016) stated the condition six years before ChatGPT was released: any benefit of offloading during learning depends on the offloaded demand being ``unnecessary with respect to the learning goal.'' The history essay teaches history. The handwriting was never the goal. Federal disability regulations already apply this reasoning to examinations. A private organization that offers an examination for licensing or education must administer it so that the result reflects what the examination measures, ``rather than reflecting the individual's impaired sensory, manual, or speaking skills (except where those skills are the factors that the examination purports to measure)'' (Examinations and Courses, 28~C.F.R. \S~36.309(b)(1)(i)). The exception is for the case in which the skill itself is what someone needs to know about.

An experiment can be built the same way. When L.-C.~Wang and Kuo (2026) tested their students with dyslexia, an experimenter read each arithmetic problem aloud ``to reduce reliance on reading skills.'' The AI system was gone, and the accommodation stayed.

A teacher may still worry that a student who dictates will never learn to write. One study has tested the worry. Flütsch Keravec et al. (2026) followed 107 fifth graders with dyslexia in Switzerland through 18 school weeks of writing lessons, in which 36 of them dictated their texts and the others wrote by hand. When all of them were tested by hand at the end, those who had dictated showed ``comparable progress.'' The students were not assigned at random, those who dictated went on writing by hand in other subjects, and a difference that was not found is not proof that none exists.

The answer can change from one person to the next, and for one person from morning to night. One of the scholars in Glazko et al. (2025) described using a chatbot to understand a reading: ``It is survival mode, I am tired, slow, and class is starting in 20 minutes.'' On another day the same reading might have been worth the struggle. A rule fixed in advance for a whole population cannot account for that difference. A teacher who knows the student often can, and so can the student.

\subsection{What the Questions Leave Out}

Table 2 applies the questions to five cases. None of the answers requires a diagnosis, although a disability will often be the reason an answer comes out as it does. The last row is the hardest case. When reading itself is being taught, a tool that reads aloud removes the thing to be learned, and whether that is harm depends on whether the instruction is working for this student. Wood et al. (2018), who pooled 22 studies and found that such tools improved the comprehension of students with reading disabilities ($d = 0.35$, or 0.24 after a correction for publication bias), separate two uses. Intervention aims to make students ``better readers independent of technology.'' Compensation is a long term solution, ``like glasses for fixing vision problems.'' They add that ``it is often unclear how to tell when intervention has failed and when students should begin to use compensation.'' For a student who is progressing, the struggle is productive. For one who has stopped, the tool gives access to every other subject, and the school still has a duty to teach reading.

The case of William~A. shows what goes wrong when that duty is not met. He made no progress toward his reading goals in high school, and the reason was the instruction. The judge who heard the evidence asked whether he could learn to read and whether doing so required something the school had not offered, and the answer to both was ``a resounding yes'' (\textit{William~A.}, 2025, p.~659). That a student has stopped learning is a reason to test the teaching before concluding anything about the student.

\begin{table}[!ht]
\centering
\caption{The Two Questions Applied to Five Cases}
\label{tab:line}
\small
\renewcommand{\arraystretch}{1.15}
\begin{tabularx}{\textwidth}{@{}>{\raggedright\arraybackslash}X>{\raggedright\arraybackslash}p{1.55in}>{\raggedright\arraybackslash}p{1.35in}>{\raggedright\arraybackslash}p{1.05in}@{}}
\toprule
Case & Does anyone need this person to do it without the tool? & Which frustration did the tool remove? & Result \\
\midrule
A clinician's treatment plans are drafted by an AI system, and the clinician's own planning declines & Yes: patients, when the system fails or errs & Does not arise & Harm \\
A student practicing fractions asks a chatbot for the answers & Yes: the student & Productive & Harm \\
A student with dysgraphia dictates a history essay & No: the essay is there to teach history & Destructive & Access \\
An adult with ADHD relies on an assistant to keep a calendar & No & Does not arise & Access \\
A student in a reading lesson has the passage read aloud by software & Yes: the student, if the instruction is working & Depends on whether the struggle still teaches this student & Depends on the student \\
\bottomrule
\end{tabularx}
\end{table}

The questions also leave out whether a support will ever be withdrawn. Even the literature that defends AI as an accommodation tends to assume that it should be. Morgan (2026) argues that denying language models to neurodivergent students may breach equality law, and also warns of ``permanent scaffolding'' and recommends ``structured fading of support.'' Fading is right where the person is learning the skill and the struggle still teaches. Elsewhere it applies the unaided baseline to the accommodation itself. A ramp is not faded. American special education law takes the same view of assistive technology: a device qualifies if it is used to ``increase, maintain, or improve the functional capabilities of a child with a disability'' (Assistive Technology Device, 34~C.F.R. \S~300.5). To maintain a capability is enough. Nothing in the definition asks whether the child will someday manage without the device.

\section{When the Finding Travels}

\subsection{A Precedent in Pain Medicine}

A finding can do harm far from the study that produced it. In 2016 the Centers for Disease Control and Prevention (CDC) issued a guideline on prescribing opioids, written for primary care clinicians who treat chronic pain in adults, and it set aside patients in active cancer treatment, palliative care, and end of life care (Dowell et al., 2016). Within three years its authors were warning that it had been applied to patients it was never written for, among them people with pain from cancer, surgery, and sickle cell crises, and that its dosage advice had been turned into fixed limits and abrupt discontinuation (Centers for Disease Control and Prevention, 2019; Dowell et al., 2019). The guideline that replaced it states that such misapplication ``contributed to patient harm, including untreated and undertreated pain,'' withdrawal, and overdose (Dowell et al., 2022).

The original advice had a defensible basis, a real danger behind it, and a stated scope. The scope was the part that others left out. Insurers, pharmacies, and policymakers took a recommendation about some patients and applied it to patients who depended on the thing it warned against (Dowell et al., 2019, 2022), and those patients were harmed by a warning that was about someone else. The parallel to AI has limits, since a body of experiments is not a federal guideline and the stakes differ. The mechanism is the same: a sound warning, a scope that goes unmentioned, and a population that relies on what the warning describes.

\subsection{An Older Precedent in Deaf Education}

Education has a precedent of its own. In September 1880 an international congress on the education of deaf people met in Milan and declared, by a vote of about 160 to 4, that speech ought to be preferred to signs (Kinsey, 1880, pp.~19--20). A second resolution went further. Using speech and signs together, it said, ``has the disadvantage of injuring speech and lip-reading, and precision of ideas,'' and teaching by speech alone was to be preferred (p.~30). One teacher told the congress that she ``gave up signs because they injured speech'' (p.~23). Thomas Gallaudet, who had used sign language for 50 years, answered that a deaf person needed it ``to lift him up from ignorance to ideas'' (p.~18). Sign language was banished from the education of deaf children, and 130 years passed before the same international congress expressed regret (Geraci \& Insolera, 2019).

The reasoning is the one now applied to AI: an aid that works will be relied on, and the unaided skill will suffer for it. Geraci and Insolera (2019) report its modern form in Italy's debate over sign language, where one medical view holds that deaf children would find signing ``so effective that they give up achieving the highest levels of proficiency in spoken language.'' The authors add that ``there is hardly any scientific proof'' of this.

The evidence is contested, and part of the contest is over what to count. Geers et al. (2017) followed 97 children with cochlear implants and found that those whose parents signed with them had weaker spoken language late in elementary school, and that those whose parents signed longest were also weaker in reading. The authors took the reading scores as a sign of a real deficit. They also allowed that parents may have gone on signing because speech was slow to come, and that a test of spoken language alone ``may have underestimated total language abilities,'' since the study had not measured what the children could sign. Pontecorvo et al. (2023) measured both languages in 56 young deaf and hard of hearing children with hearing parents. The children who knew more signs also knew more spoken words, and their vocabularies in the two languages together were comparable to those of hearing children. That study cannot establish cause either. It does show that a score for speech alone leaves out much of what such children know.

The children paid for a policy that was meant to help them. Hall (2017) describes sign language as a common ``last resort,'' recommended only after a child has visibly failed to develop speech. The years in which a first language is acquired are few, and a deaf child who spends them failing at speech may lose the chance to acquire any language fully. The comparison with AI has a limit, because a sign language is a language with a community that uses it, and an AI system is a device. What the two cases share is the reasoning of those who would take the aid away. The first question in Section VI could have been asked in Milan: who needed these children to do without signs?

\subsection{From the Laboratory to the School Board}

With AI, the first step has been taken in the research literature. Paglialunga and Melogno (2025), after finding that every study they reviewed showed a benefit for students with learning disabilities, caution that such students ``need to strengthen, not bypass, their cognitive functions,'' and warn of ``performance illusions that dissipate when support is removed.'' As evidence that heavy use of AI has such effects, they cite Kosmyna et al. (2025) and an earlier version of Bastani et al. (2025). Both are in Table 1. Neither mentions a disabled participant. Results from samples in which no one is reported to have a learning disability have become a caution about students who do.

The second step has been taken in public. In July 2026 the school board of Fairfax County, Virginia, prohibited generative AI for elementary school students. Arguing that the measure did not go far enough, one member said that to permit such tools in familiar software would mean ``that we are allowing cognitive offloading. We are allowing our students to take the easy way out when we are here to challenge them'' (Lopez, 2026a). The research term now came with a moral judgment, and it left out the people Risko and Gilbert (2016) had put first. New York City's public schools have suspended generative AI for students through the eighth grade, explaining that these systems ``can make it easier for students to bypass thinking they need to do themselves'' (New York City Public Schools, 2026). Los Angeles has blocked the tools on district devices for an estimated 378,000 students, in a decision that surprised members of its own board, and the local report of the decision does not mention disabled students (Dale, 2026).

These policies have reasons, and protecting young children while they learn to read and do arithmetic is one of the best. Under the two questions, much of what they forbid would be forbidden anyway. What they leave out is the student for whom the tool was access.

\subsection{Access by Paperwork}

Policy on AI in education has said little about students with learning disabilities. Shin et al. (2026) examined 12 documents issued in the United States between 2015 and 2025. Two specifically addressed learning disabilities, and one of the two was the trial court's decision in the case of William~A. Where disabled students are remembered, they are remembered as an exception. New York City's policy does not apply to assistive technology provided through an IEP or a Section 504 plan. The city adds that the policy ``limits unnecessary AI and screen use, not necessary use,'' and that disabled students will keep the other tools they need (New York City Public Schools, 2026). Those are real protections, and federal law supports them: the team that writes a child's IEP must consider whether the child needs assistive technology (Development, Review, and Revision of IEP, 34~C.F.R. \S~300.324(a)(2)(v)). They also bring back the problem described in Section VI. The city leaves the need for assistive technology to the team behind the student's IEP or 504 plan, so access depends on a document, and many disabled children do not have one. In a national survey conducted in 2014, 54.4 percent of children with current ADHD had an IEP or a 504 plan, and children with private insurance were 96 percent more likely than children with public insurance to have a 504 plan (DuPaul et al., 2019). Shepherd (2026) describes the same arrangement in universities that prohibit AI generally and permit it as an individual adjustment. The disabled student who uses it ``must disclose, evidence, and register that use through the same bureaucratic apparatus that already deters disclosure.''

Officials know that many disabled students have no such document. At the July meeting in Fairfax, a board member moved for a study of whether students with a documented medical or developmental need could opt out of school devices, and observed that ``not every student has a 504 plan'' and ``not every student has an IEP,'' that obtaining one is ``costly, time-intensive,'' and that a larger number of students have ADHD or other conditions (Lopez, 2026a). The motion was about students whom devices make worse, and the observation is just as true of the students whom they help. In October, the chair of the committee reviewing Fairfax's permanent policies said that the drafts, which already made some exceptions for students with individual learning plans and 504 accommodations, did not yet have ``a strong enough accessibility connection'' and that students who use assistive devices had to be ``captured and protected'' (Lopez, 2026b). A vote is expected in February 2027. The two questions could be asked there of every student, with no paperwork at all.

\section{Objections}

\subsection{Disabled People Can Be Deskilled Too}

They can, and Section V says so. The objection would defeat an argument that offloading is always access for disabled people, which this paper rejects. A disabled student who wants to learn algebra and is given the answers has been harmed, and the second question identifies the harm without asking about the disability.

\subsection{The Studies Never Claimed to Cover Disabled People}

Several of them are careful about scope (Ba et al., 2024; Kosmyna et al., 2025; Maier et al., 2026), and a study is entitled to its question. The complaint is that the scope is unstated on this one point. Kosmyna et al. (2025) report the age, gender, university, and level of study of their participants, and they say what a larger study should add: other professions, other age groups, and a better balance of genders. Disability is on neither list. A school board has no means of learning from the paper that the finding was never examined in the students to whom the policy will matter most.

\subsection{A Tool Can Be Taken Away}

Systems fail, prices rise, and companies discontinue products. A person who depends on a tool is exposed to all of it, and preserving the unaided skill can look like the safe choice. Where the skill can be preserved, the first question allows for that: a person who may be caught without the tool has a reason to keep the ability. Where it cannot, the advice amounts to practicing the loss in advance. People who use wheelchairs are exposed to broken elevators, and the remedy is to repair the elevator. Federal regulations require public entities to keep accessible features ``in operable working condition'' (Maintenance of Accessible Features, 28~C.F.R. \S~35.133(a)). If withdrawal is the danger, then the policy that follows is secure access, and a policy of withdrawal is the danger itself.

\subsection{Everyone Will Claim Access}

If no one has to prove a disability, anyone can say that a tool removes the destructive kind of frustration. Some will say so and be wrong. The questions do not depend on taking anyone's word. They ask about the task and its purpose, and a teacher who has decided what an assignment is for can answer them for a student with no diagnosis as readily as for a student with four. The second question identifies those who offload what they are supposed to be learning, whoever they are. Those who offload something no one needs from them have done no harm, and there is nothing to prevent.

\section{What Reporting Would Change}

Three changes in reporting would keep the finding to the people it covers, and none of them alters an experiment's design.

First, state whether disability was recorded, and state who was removed. A sentence is sufficient. ``Participants were not asked about disability'' tells a policymaker something that silence does not, and a screen for unaided skill should be described in the abstract of any paper whose conclusion concerns unaided skill. H.~Lee et al. (2026) already ask authors who did not collect demographic information to say why. Reporting standards could ask for the sentence. A new checklist for studies of AI in education has 30 items, among them the demographics of the learners and any steps taken to ensure accessibility, and none of the 30 asks about disability (Allison, 2026).

Second, report distributions and patterns of use along with the average. G.~Liu et al. (2026) and Franco et al. (2026) already do so, and their most useful findings are there. Paglialunga and Melogno (2025) make a related request, that studies whose samples include students with learning disabilities report results for them separately, and Shepherd (2026) asks universities to report outcomes ``broken down by disability status and type.'' Thomas et al. (2024) show that it can be done. In a study of human tutors working alongside AI software in two middle schools, they reported results separately for students with and without IEPs, and the students with disabilities seemed to benefit at least as much as their classmates.

Third, say for whom the finding has not been tested. Researchers cannot control what a school board does with a result. They can make sure the school board does not have to guess at the most important limit.

Policymakers can do something similar. Before a restriction justified by deskilling research is adopted, its authors can ask whom the research reported, whether anyone needs the restricted task done unaided, and which frustration the restricted tool was removing. A policy that has asked those questions will still protect the child who is learning fractions.

\section{Limitations}

The audit measures what reports say. A study that recorded disability and did not report it would be coded here as silent. So would a study that reported it only in a separate supplement, because the appendix to Bastani et al. (2025) was the only separate supplement searched. The author checked every mark in Table 1, but no second coder worked on them and agreement was not measured. Silence is also weak evidence about who took part, and Section III argues that disabled people probably were in these samples; the paper cannot say how many or how they fared. The first set comes from a comparison restricted to students, and the second set is a selection, so the count describes these 24 studies and does not estimate a rate for the field. Reports were searched for a list of terms, and an unusual description of a disability could have been missed.

The claim that disabled people have the most to gain rests on reasoning, on first person accounts, on the record of one court case, and on a small literature at risk of bias. Few studies compare what disabled and nondisabled people gain, and the claim has not been demonstrated. The evidence on training in Section IV concerns ADHD and one type of intervention, and the uneven profile is described here for neurodevelopmental conditions; intellectual disability, acquired brain injury, and psychiatric, sensory, and physical disabilities raise questions the paper has not addressed. The profile also does not belong to every neurodivergent person.

The two questions are untested as a tool for decisions, and people of good faith will answer them differently for the same student. The comparisons with the opioid guideline and with deaf education concern a mechanism, and this paper documents no case in which a disabled person has lost an accommodation because of deskilling research.

\section{Future Work}

Two questions follow directly. The first is how common the silence is. The audit could be repeated over a systematic sample of human and AI interaction studies, with supplements included and with two independent coders, which would turn a count of 24 into an estimate for the field and show whether reporting is improving. H.~Lee et al. (2026) have published the list of the 450 studies they coded, and it would be a ready sample. The second is how the finding travels. School policies on AI are public records, and so are the meetings that produce them. Tracing which studies are cited in those records, what is said about their samples, and whether an exception for disabled students was present in the first draft or added later would test the mechanism described in Section VII. It would also show whether the comparison with the opioid guideline is a warning that was heeded or one that came too late.

\section{Conclusion}

The chairs in \textit{WALL-E} are frightening only to someone who does not need one. Research on AI and deskilling shares that point of view. It gives people a tool, takes it away, and measures what is left, and in 24 studies it reports three disabled participants. For many people the measure works well enough, and the warning that follows from it deserves to be heard: someone who is trying to learn should not have the learning done for them. For a person with a high ceiling and holes in the floor, the same measure finds the hole and calls it the person.

The line between harm and access can be drawn without asking anyone for a diagnosis. A court has already found both sides of it in a single student. Schools have also drawn it in the wrong place, when deaf children were kept from signing for the sake of their speech. Ask whether anybody needs this person to do the task without the tool. If the person is trying to learn it, ask which kind of frustration the tool removed. Those questions protect the child who is learning fractions and the adult who could never keep a calendar, and they protect a disabled child who is learning fractions too. Before the next warning is written, there is one question to ask ahead of both: for whom does this not ring true?

\tailpiece

\newpage
\section*{Acknowledgments}

The author has neurodevelopmental conditions and uses speech-to-text software (Wispr Flow) and a large language model (Anthropic Claude) as assistive technology to transcribe, clean up transcription artifacts, and format dictated analysis. All intellectual contributions, research questions, theoretical arguments, methodological decisions, and conclusions are solely the author's own.

Correspondence concerning this article should be addressed to Travis Gilly, Real Safety AI Foundation, Illinois, United States. Email: \texttt{t.gilly@ai-literacy-labs.org}.

\vspace{1.5em}

\newpage
\section*{References}
\raggedbottom
\interlinepenalty=10000
\widowpenalty=150
\clubpenalty=150

\begin{list}{}{%
  \setlength{\leftmargin}{0.5in}%
  \setlength{\itemindent}{-0.5in}%
  \setlength{\listparindent}{0pt}%
  \setlength{\itemsep}{2.6pt}%
  \setlength{\parsep}{0pt}%
  \setlength{\topsep}{0pt}%
}\small

\item Allison, J. (2026). RAISE the standard: A framework for transparent reporting of artificial intelligence studies in education. \textit{Journal of Educational Computing Research}, \textit{64}(1), 3--15. \url{https://doi.org/10.1177/07356331251377430}

\item Assistive technology device, 34 C.F.R. \S~300.5 (2026).

\item Ba, H., Zhang, L., \& Yi, Z. (2024). Enhancing clinical skills in pediatric trainees: A comparative study of ChatGPT-assisted and traditional teaching methods. \textit{BMC Medical Education}, \textit{24}, 558. \url{https://doi.org/10.1186/s12909-024-05565-1}

\item Bassner, P., Lenk-Ostendorf, B., Beinstingel, R., Wasner, T., \& Krusche, S. (2026). Less stress, better scores, same learning: The dissociation of performance and learning in AI-supported programming education. \textit{Computers and Education: Artificial Intelligence}, \textit{10}, 100537. \url{https://doi.org/10.1016/j.caeai.2025.100537}

\item Bastani, H., Bastani, O., Sungu, A., Ge, H., Kabakcı, Ö., \& Mariman, R. (2025). Generative AI without guardrails can harm learning: Evidence from high school mathematics. \textit{Proceedings of the National Academy of Sciences}, \textit{122}(26), e2422633122. \url{https://doi.org/10.1073/pnas.2422633122}

\item Bennett, C. L., Brady, E., \& Branham, S. M. (2018). Interdependence as a frame for assistive technology research and design. In \textit{Proceedings of the 20th International ACM SIGACCESS Conference on Computers and Accessibility} (pp. 161--173). Association for Computing Machinery. \url{https://doi.org/10.1145/3234695.3236348}

\item Bjork, E. L., \& Bjork, R. (2011). Making things hard on yourself, but in a good way: Creating desirable difficulties to enhance learning. In M. A. Gernsbacher, R. W. Pew, L. M. Hough, \& J. R. Pomerantz (Eds.), \textit{Psychology and the real world: Essays illustrating fundamental contributions to society} (pp. 55--64). Worth Publishers.

\item Brisenden, S. (1986). Independent living and the medical model of disability. \textit{Disability, Handicap \& Society}, \textit{1}(2), 173--178. \url{https://doi.org/10.1080/02674648666780171}

\item Centers for Disease Control and Prevention. (2019, April 24). \textit{CDC advises against misapplication of the Guideline for Prescribing Opioids for Chronic Pain} [Media statement]. \url{https://archive.cdc.gov/www_cdc_gov/media/releases/2019/s0424-advises-misapplication-guideline-prescribing-opioids.html}

\item Chen, X. (2026). Layer-sensitive cognitive offloading in generative AI-assisted writing: Supported performance and independent no-AI outcomes. \textit{Frontiers in Psychology}, \textit{17}, 1906199. \url{https://doi.org/10.3389/fpsyg.2026.1906199}

\item Contractor, Z., \& Reyes, G. (2026). \textit{Experimental evidence on the learning impact of generative AI} (Version of October 4, 2026). arXiv. \url{https://doi.org/10.48550/arXiv.2607.08849}

\item Cunningham, S., Russell, A. M., Lidington, E., \& Shiely, F. (2025). Lack of data collection in clinical trials prevents us from evaluating inclusion of people with disabilities. \textit{Journal of Clinical Epidemiology}, \textit{181}, 111715. \url{https://doi.org/10.1016/j.jclinepi.2025.111715}

\item Dai, X., Wen, Z., Jiang, J., Liu, H., \& Zhang, Y. (2025). \textit{How students use AI feedback matters: Experimental evidence on physics achievement and autonomy}. arXiv. \url{https://doi.org/10.48550/arXiv.2505.08672}

\item Dale, M. (2026, September 2). LAUSD students barred from AI use, in a surprise to school board and parents. \textit{LAist}. \url{https://laist.com/news/education/lausd-students-barred-artificial-intelligence-tools}

\item Danaher, J. (2019). The rise of the robots and the crisis of moral patiency. \textit{AI \& Society}, \textit{34}(1), 129--136. \url{https://doi.org/10.1007/s00146-017-0773-9}

\item De Simone, M. E., Tiberti, F., Barrón Rodríguez, M., Manolio, F., Mosuro, W., \& Dikoru, E. J. (2025). \textit{From chalkboards to chatbots: Evaluating the impact of generative AI on learning outcomes in Nigeria} (Policy Research Working Paper 11125). World Bank.

\item Development, review, and revision of IEP, 34 C.F.R. \S~300.324 (2026).

\item Dowell, D., Haegerich, T. M., \& Chou, R. (2016). CDC guideline for prescribing opioids for chronic pain: United States, 2016. \textit{JAMA}, \textit{315}(15), 1624--1645. \url{https://doi.org/10.1001/jama.2016.1464}

\item Dowell, D., Haegerich, T., \& Chou, R. (2019). No shortcuts to safer opioid prescribing. \textit{New England Journal of Medicine}, \textit{380}(24), 2285--2287. \url{https://doi.org/10.1056/NEJMp1904190}

\item Dowell, D., Ragan, K. R., Jones, C. M., Baldwin, G. T., \& Chou, R. (2022). CDC clinical practice guideline for prescribing opioids for pain: United States, 2022. \textit{MMWR Recommendations and Reports}, \textit{71}(3), 1--95. \url{https://doi.org/10.15585/mmwr.rr7103a1}

\item Doyle, N. (2020). Neurodiversity at work: A biopsychosocial model and the impact on working adults. \textit{British Medical Bulletin}, \textit{135}(1), 108--125. \url{https://doi.org/10.1093/bmb/ldaa021}

\item DuPaul, G. J., Chronis-Tuscano, A., Danielson, M. L., \& Visser, S. N. (2019). Predictors of receipt of school services in a national sample of youth with ADHD. \textit{Journal of Attention Disorders}, \textit{23}(11), 1303--1319. \url{https://doi.org/10.1177/1087054718816169}

\item Duperrin, B. (2025, March 5). \textit{AI in the workplace: Avoiding the Wall-E effect}. \url{https://www.duperrin.com/english/2025/03/05/ia-workplace-cognitive-impairment-ecological-disaster/}

\item Durand, G., Arbone, I.-S., \& Wharton, M. (2020). Reduced organizational skills in adults with ADHD are due to deficits in persistence, not in strategies. \textit{PeerJ}, \textit{8}, e9844. \url{https://doi.org/10.7717/peerj.9844}

\item Ehsan, U., Passi, S., Saha, K., McNutt, T., Riedl, M. O., \& Alcorn, S. (2026). From future of work to future of workers: Addressing asymptomatic AI harms to foster dignified human-AI interaction. In \textit{Proceedings of the 2026 CHI Conference on Human Factors in Computing Systems}. Association for Computing Machinery. \url{https://doi.org/10.1145/3772318.3791081}

\item Examinations and courses, 28 C.F.R. \S~36.309 (2026).

\item Ferdman, A. (2025). AI deskilling is a structural problem. \textit{AI \& Society}, \textit{41}(4), 3001--3013. \url{https://doi.org/10.1007/s00146-025-02686-z}

\item Fischer, M., Rau, H. A., \& Rilke, R. M. (2025). \textit{AI tutoring enhances student learning without crowding out reading effort} (Discussion Paper No. 18338). IZA Institute of Labor Economics.

\item Flütsch Keravec, S., Schneider, H., \& Hartmann, E. (2026). Writing acquisition and modality-effect of speech-to-text technology: An intervention study with students with dyslexia. \textit{Reading \& Writing Quarterly}. Advance online publication. \url{https://doi.org/10.1080/10573569.2026.2664964}

\item Franco, C., Irmert, N., \& Isaksson, S. (2026). \textit{Does AI help or hurt learning?} (Working Paper 2026:2). Lund University. \url{https://lup.lub.lu.se/record/4c5d3458-4561-4e97-9411-cee346f6c984}

\item Gan, W., Ouyang, J., Li, H., Xue, Z., Zhang, Y., Dong, Q., Huang, J., Zheng, X., \& Zhang, Y. (2024). Integrating ChatGPT in orthopedic education for medical undergraduates: Randomized controlled trial. \textit{Journal of Medical Internet Research}, \textit{26}, e57037. \url{https://doi.org/10.2196/57037}

\item Geers, A. E., Mitchell, C. M., Warner-Czyz, A., Wang, N.-Y., Eisenberg, L. S., \& the CDaCI Investigative Team. (2017). Early sign language exposure and cochlear implantation benefits. \textit{Pediatrics}, \textit{140}(1), e20163489. \url{https://doi.org/10.1542/peds.2016-3489}

\item Geraci, C., \& Insolera, H. (2019). The `language issue': The struggle and path to the recognition of LIS. In M. De Meulder, J. J. Murray, \& R. L. McKee (Eds.), \textit{The legal recognition of sign languages: Advocacy and outcomes around the world} (pp. 176--190). Multilingual Matters. \url{https://doi.org/10.21832/9781788924016-013}

\item Gilly, T. (2026a). \textit{The accessibility paradox: Method-of-administration disparate impact and the recursive failure of disability rights enforcement architecture}. Real Safety AI Foundation. \url{https://realsafetyai.org/research/w98xe4/}

\item Gilly, T. (2026b). \textit{I am not allowed: The voice Thinking Machines Lab wants in every ear}. Real Safety AI Foundation. \url{https://realsafetyai.org/research/awjf58/}

\item Glazko, K., Cha, J., Lewis, A., Kosa, B., Wimer, B. L., Zheng, A., Zheng, Y., \& Mankoff, J. (2025). Autoethnographic insights from neurodivergent GAI ``power users.'' In \textit{Proceedings of the 2025 CHI Conference on Human Factors in Computing Systems}. Association for Computing Machinery. \url{https://doi.org/10.1145/3706598.3713670}

\item Hall, W. C. (2017). What you don't know can hurt you: The risk of language deprivation by impairing sign language development in deaf children. \textit{Maternal and Child Health Journal}, \textit{21}(5), 961--965. \url{https://doi.org/10.1007/s10995-017-2287-y}

\item Hou, X., Xiao, B., Liu, H., \& Mueller, S. (2026). \textit{The role of instructional guidance in generative AI-assisted learning: Empirical evidence from construction engineering education}. arXiv. \url{https://doi.org/10.48550/arXiv.2606.05509}

\item Huang, S., Wen, C., Bai, X., Li, S., Wang, S., Wang, X., \& Yang, D. (2025). Exploring the application capability of ChatGPT as an instructor in skills education for dental medical students: Randomized controlled trial. \textit{Journal of Medical Internet Research}, \textit{27}, e68538. \url{https://doi.org/10.2196/68538}

\item Individuals with Disabilities Education Act, 20 U.S.C. \S~1400 (2004).

\item Jang, J., Carrington, P., \& Begel, A. (2026). From autonomy to sovereignty: A new telos for socially assistive technology. In \textit{Proceedings of the 2026 CHI Conference on Human Factors in Computing Systems}. Association for Computing Machinery. \url{https://doi.org/10.1145/3772318.3791585}

\item Kaßens-Noor, E., \& Hintze, A. (2020). Cities of the future? The potential impact of artificial intelligence. \textit{AI}, \textit{1}(2), 192--197. \url{https://doi.org/10.3390/ai1020012}

\item Kavadella, A., Dias da Silva, M. A., Kaklamanos, E. G., Stamatopoulos, V., \& Giannakopoulos, K. (2024). Evaluation of ChatGPT's real-life implementation in undergraduate dental education: Mixed methods study. \textit{JMIR Medical Education}, \textit{10}, e51344. \url{https://doi.org/10.2196/51344}

\item Kazemitabaar, M., Chow, J., Ma, C. K. T., Ericson, B. J., Weintrop, D., \& Grossman, T. (2023). Studying the effect of AI code generators on supporting novice learners in introductory programming. In \textit{Proceedings of the 2023 CHI Conference on Human Factors in Computing Systems}. Association for Computing Machinery. \url{https://doi.org/10.1145/3544548.3580919}

\item King, C. (2016). Learning disability and the extended mind. \textit{Essays in Philosophy}, \textit{17}(2), 38--68. \url{https://doi.org/10.7710/1526-0569.1556}

\item Kinsey, A. A. (1880). \textit{Report of the proceedings of the International Congress on the Education of the Deaf, held at Milan, September 6th--11th, 1880}. W. H. Allen. \url{https://archive.org/details/reportproceedin00deafgoog}

\item Kirvin-Quamme, A., Kissinger, J., Quinlan, L., Montgomery, R., Chernenok, M., Pirner, M. C., Pajarito, S., Rapoport, S., Wicks, P., Darcy, A., Greene, C. J., \& Robinson, A. (2024). Common practices for sociodemographic data reporting in digital mental health intervention research: A scoping review. \textit{BMJ Open}, \textit{14}(2), e078029. \url{https://doi.org/10.1136/bmjopen-2023-078029}

\item Kosmyna, N., Hauptmann, E., Yuan, Y. T., Situ, J., Liao, X.-H., Beresnitzky, A. V., Braunstein, I., \& Maes, P. (2025). \textit{Your brain on ChatGPT: Accumulation of cognitive debt when using an AI assistant for essay writing task}. arXiv. \url{https://doi.org/10.48550/arXiv.2506.08872}

\item LearnLM Team. (2026). \textit{Teaching with Gemini: Measuring the impact of Guided Learning on student mathematics progress in Sierra Leone}. Google and Fab AI. \url{https://goo.gle/LearnLM-SierraLeone-May26}

\item Lee, H., Sidnam-Mauch, E., Mendoza, S., Wane, K., Knijnenburg, B., McGregor, S., \& Caine, K. (2026). Who are the humans in HCAI? Systematic review of demographic reporting practices in AI research with recommendations for transparency and accountability. In \textit{Proceedings of the 2026 ACM Conference on Fairness, Accountability, and Transparency} (pp. 1025--1047). Association for Computing Machinery. \url{https://doi.org/10.1145/3805689.3812246}

\item Lee, H.-P., Sarkar, A., Tankelevitch, L., Drosos, I., Rintel, S., Banks, R., \& Wilson, N. (2025). The impact of generative AI on critical thinking: Self-reported reductions in cognitive effort and confidence effects from a survey of knowledge workers. In \textit{Proceedings of the 2025 CHI Conference on Human Factors in Computing Systems}. Association for Computing Machinery. \url{https://doi.org/10.1145/3706598.3713778}

\item Lehmann, M., Cornelius, P. B., \& Sting, F. J. (2025). \textit{AI meets the classroom: When do large language models harm learning?} arXiv. \url{https://doi.org/10.48550/arXiv.2409.09047}

\item Liu, C., Guo, J., Gao, R., Chen, X., Zhu, Q., \& Chang, P. (2026). Borrowed or kept? How self-generation-first and direct-adoption AI workflows shape immediate unaided reasoning. \textit{Frontiers in Psychology}, \textit{17}, 1910545. \url{https://doi.org/10.3389/fpsyg.2026.1910545}

\item Liu, G., Christian, B., Dumbalska, T., Bakker, M. A., \& Dubey, R. (2026). \textit{AI assistance reduces persistence and hurts independent performance}. Conference on Language Modeling. \url{https://doi.org/10.48550/arXiv.2604.04721}

\item Lopez, M. S. (2026a, July 23). Fairfax County School Board approves restrictions on generative AI, digital devices. \textit{FFXnow}. \url{https://www.ffxnow.com/2026/07/23/fairfax-county-school-board-approves-restrictions-on-generative-ai-digital-devices/}

\item Lopez, M. S. (2026b, November 2). New FCPS policies governing educational technology, use of AI start to take shape. \textit{FFXnow}. \url{https://www.ffxnow.com/2026/11/02/new-fcps-policies-governing-educational-technology-use-of-ai-start-to-take-shape/}

\item Maier, S., Schwabe, K., Schneider, M., \& Feuerriegel, S. (2026). \textit{Designing against deskilling: Metacognitive feedback reduces cognitive offloading to LLM assistants}. arXiv. \url{https://doi.org/10.48550/arXiv.2609.20143}

\item Maintenance of accessible features, 28 C.F.R. \S~35.133 (2026).

\item Matta, D. (2026). \textit{Beyond AI cognitive deskilling: The reallocation of human cognition}. Zenodo. \url{https://doi.org/10.5281/zenodo.22297018}

\item Mladenov, T. (2026). AI and disabled people's independent living: A framework for analysis. \textit{AI \& Society}, \textit{41}(3), 2593--2605. \url{https://doi.org/10.1007/s00146-025-02642-x}

\item Morgan, D. (2026). Reasonable adjustments for neurodivergent students in higher education: Generative AI, accessibility, and mediated authorship. \textit{Disability \& Society}, \textit{41}(7), 1836--1856. \url{https://doi.org/10.1080/09687599.2026.2667528}

\item Murdoch, D., English, A. R., Hintz, A., \& Tyson, K. (2020). Feeling heard: Inclusive education, transformative learning, and productive struggle. \textit{Educational Theory}, \textit{70}(5), 653--679. \url{https://doi.org/10.1111/edth.12449}

\item Nakamura, D. (2026). Augmentation or erosion? Regulating cognitive offloading in generative AI-supported STEM learning. \textit{Educational Psychology Review}, \textit{38}(1), 124. \url{https://doi.org/10.1007/s10648-026-10224-6}

\item New York City Public Schools. (2026). \textit{Guidance on artificial intelligence (AI) and screen time}. \url{https://www.schools.nyc.gov/about-us/policies/guidance-on-artificial-intelligence}

\item Oleson, A., Xie, B., Salac, J., Everson, J., Kivuva, F. M., \& Ko, A. J. (2022). A decade of demographics in computing education research: A critical review of trends in collection, reporting, and use. In \textit{Proceedings of the 2022 ACM Conference on International Computing Education Research} (Vol. 1, pp. 323--343). Association for Computing Machinery. \url{https://doi.org/10.1145/3501385.3543967}

\item Paglialunga, A., \& Melogno, S. (2025). The effectiveness of artificial intelligence-based interventions for students with learning disabilities: A systematic review. \textit{Brain Sciences}, \textit{15}(8), 806. \url{https://doi.org/10.3390/brainsci15080806}

\item Perez Casanovas, À., Castellví Obiols, P., \& Lidón Moyano, C. (2026). Cognitive enhancement or social atrophy? Generative AI, neurodiversity, and human flourishing [Abstract]. \textit{Human Affairs}, \textit{36}(4), 638--654. \url{https://doi.org/10.1515/humaff-2025-0108}

\item Pontecorvo, E., Higgins, M., Mora, J., Lieberman, A. M., Pyers, J., \& Caselli, N. K. (2023). Learning a sign language does not hinder acquisition of a spoken language. \textit{Journal of Speech, Language, and Hearing Research}, \textit{66}(4), 1291--1308. \url{https://doi.org/10.1044/2022_JSLHR-22-00505}

\item Pratt, W. J. (2026). The imperative to cheat: AI as cognitive integration technology for neurodivergent knowledge production. \textit{AI \& Society}, \textit{41}(10), 10119--10126. \url{https://doi.org/10.1007/s00146-026-03210-7}

\item Risko, E. F., \& Gilbert, S. J. (2016). Cognitive offloading. \textit{Trends in Cognitive Sciences}, \textit{20}(9), 676--688. \url{https://doi.org/10.1016/j.tics.2016.07.002}

\item Seung, Y. (2026, June 8). \textit{Cognitive offloading in the age of AI: Opportunities, challenges, and mechanisms}. Center for Innovation, Design, and Digital Learning. \url{https://ciddl.org/cognitive-offloading-in-the-age-of-ai-opportunities-challenges-and-mechanisms/}

\item Shen, J. H., \& Tamkin, A. (2026). \textit{How AI impacts skill formation} (Version of November 23, 2026). arXiv. \url{https://doi.org/10.48550/arXiv.2601.20245}

\item Shepherd, N. J. (2026). Against prohibition: Generative AI, disabled students, and the case for critically governed inclusion in higher education. \textit{International Social Sciences and Education Journal}, \textit{4}(3), 30--38. \url{https://doi.org/10.61424/issej.v4i3.963}

\item Shin, M., Deniz, F., Watson, L., Dieterich, C., Ewoldt, K. B., Johnson, F., Kong, J. E., Lee, S. H., \& Whitehurst, A. (2026). Addressing the void of AI policies in education for students with specific learning disabilities. \textit{Learning Disability Quarterly}, \textit{49}(3), 134--146. \url{https://doi.org/10.1177/07319487251412879}

\item Siritzky, E. M., Cox, P. H., Nadler, S. M., Grady, J. N., Kravitz, D. J., \& Mitroff, S. R. (2023). Standard experimental paradigm designs and data exclusion practices in cognitive psychology can inadvertently introduce systematic ``shadow'' biases in participant samples. \textit{Cognitive Research: Principles and Implications}, \textit{8}(1), 66. \url{https://doi.org/10.1186/s41235-023-00520-y}

\item Siyan, L., Bianchi, F., Zou, J., \& Zhou, K. (2026). \textit{Human-AI conversational behaviors predict unassisted task performance}. arXiv. \url{https://doi.org/10.48550/arXiv.2610.09547}

\item Solé, R., Ruffini, G., Castaldo, F., Tuccio, M., Seoane, L. F., De Domenico, M., Elena, S. F., Krakauer, D. C., \& Levin, M. (2026). \textit{Large-language models as a cognitive virus}. arXiv. \url{https://doi.org/10.48550/arXiv.2609.03344}

\item Stanton, A. (Director). (2008). \textit{WALL-E} [Film]. Walt Disney Pictures; Pixar Animation Studios.

\item Tang, X., Lin, T., Li, J., \& Wu, S. (2026). Cripping AI: Reimagining AI through lived disability experiences. In \textit{Proceedings of the 2026 ACM Conference on Fairness, Accountability, and Transparency} (pp. 3508--3536). Association for Computing Machinery. \url{https://doi.org/10.1145/3805689.3806744}

\item Thomas, D. R., Gatz, E., Gupta, S., Aleven, V., \& Koedinger, K. R. (2024). The neglected 15\%: Positive effects of hybrid human-AI tutoring among students with disabilities. In A. M. Olney, I.-A. Chounta, Z. Liu, O. C. Santos, \& I. I. Bittencourt (Eds.), \textit{Artificial intelligence in education: 25th International Conference, AIED 2024, proceedings, part I} (pp. 409--423). Springer. \url{https://doi.org/10.1007/978-3-031-64302-6_29}

\item Wang, G., Wang, W., Yang, D., \& Ren, J. (2026). Generative AI, cognitive offloading, and learner agency in higher education: A scoping review. \textit{Behavioral Sciences}, \textit{16}(7), 1150. \url{https://doi.org/10.3390/bs16071150}

\item Wang, L.-C., \& Kuo, H.-C. (2026). AI chatbots and dyslexia: How AI chatbots empower students with dyslexia to master arithmetic word problems. \textit{Journal of Learning Disabilities}. Advance online publication. \url{https://doi.org/10.1177/00222194261450136}

\item Welsch, R. (2026). \textit{When the AI leaves the Tailorshop: Measuring what an LLM advisor leaves behind in complex problem solving}. arXiv. \url{https://doi.org/10.48550/arXiv.2610.00163}

\item Westwood, S. J., Parlatini, V., Rubia, K., Cortese, S., \& Sonuga-Barke, E. J. S. (2023). Computerized cognitive training in attention-deficit/hyperactivity disorder (ADHD): A meta-analysis of randomized controlled trials with blinded and objective outcomes. \textit{Molecular Psychiatry}, \textit{28}(4), 1402--1414. \url{https://doi.org/10.1038/s41380-023-02000-7}

\item \textit{William A. v. Clarksville-Montgomery County School System}, 127 F.4th 656 (6th Cir. 2025).

\item Wood, S. G., Moxley, J. H., Tighe, E. L., \& Wagner, R. K. (2018). Does use of text-to-speech and related read-aloud tools improve reading comprehension for students with reading disabilities? A meta-analysis. \textit{Journal of Learning Disabilities}, \textit{51}(1), 73--84. \url{https://doi.org/10.1177/0022219416688170}

\item World Health Organization. (2024, January 2). \textit{Assistive technology} [Fact sheet]. \url{https://www.who.int/news-room/fact-sheets/detail/assistive-technology}

\item World Health Organization. (2026, December 1). \textit{Disability} [Fact sheet]. \url{https://www.who.int/news-room/fact-sheets/detail/disability-and-health}

\item Wu, S., Belem, C. G., Fu, S., Steyvers, M., \& Smyth, P. (2026). How AI assistance affects human skill development: A study of learning with logic puzzles. In \textit{Proceedings of the 2026 ACM Conference on Human-AI Complementarity and Alignment} (pp. 88--96). Association for Computing Machinery. \url{https://doi.org/10.1145/3834580.3838741}

\item Yan, L., Greiff, S., Lodge, J. M., \& Gašević, D. (2025). Distinguishing performance gains from learning when using generative AI. \textit{Nature Reviews Psychology}, \textit{4}(7), 435--436. \url{https://doi.org/10.1038/s44159-025-00467-5}

\item Žakula, S., \& Matić, U. (2023). The motif of the ``lost paradise'' in blockbuster films set in the post-apocalypse. \textit{Glasnik Etnografskog instituta}, \textit{71}(3), 117--136. \url{https://doi.org/10.2298/GEI2303115Z}

\item Zhang, L., Carter, R. A., Jr., Liu, Y., \& Peng, P. (2026). Let's CHAT about artificial intelligence for students with disabilities: A systematic literature review and meta-analysis. \textit{Review of Educational Research}, \textit{96}(1), 215--257. \url{https://doi.org/10.3102/00346543241293424}
\end{list}

\end{document}